# Spin-resolved cooperative interlayer trions with tenfold-enhanced binding

Zhaoran Xu[1,†], Soonyoung Cha[1,2†], Hongyu Yao[1], Takashi Taniguchi[3], Kenji Watanabe[4], Andrew Y. Joe[1], Nathaniel M. Gabor[1*], & Chun Hung Lui[1*]

[1] Department of Physics and Astronomy, University of California, Riverside, CA, USA.

[2] Division of Electrical Engineering, Sookmyung Women’s University, Seoul, Korea.

[3] Research Center for Materials Nanoarchitectonics, National Institute for Materials Science, Tsukuba, Japan.

[4] Research Center for Electronic and Optical Materials, National Institute for Materials Science, Tsukuba, Japan.

[†] These authors contributed equally to this work.

[*] Corresponding authors: nathaniel.gabor@ucr.edu and joshua.lui@ucr.edu

The binding of charged excitonic complexes depends on the balance between electron–hole attraction and electron–electron repulsion, yet controlling this balance remains a fundamental challenge. In conventional interlayer trions, a resident electron occupies the same layer as the photogenerated electron, whereas the hole resides in the opposite layer. The resulting strong intralayer repulsion and weak interlayer attraction frustrate trion binding, yielding binding energies of only ~6 meV. Here we demonstrate cooperative interlayer trions in bilayer $MoS_2$, in which the resident electron instead shares a layer with the photogenerated hole, strengthening electron–hole attraction while weakening electron–electron repulsion. Using helicity-resolved magneto-optical spectroscopy, we identify two such trions with antiparallel and parallel electron spins. After correcting for hybridization with the B exciton and extrapolating to zero electron density, their intrinsic optical binding energies are $69.4 \pm 3.5$ meV and $57.4 \pm 2.1$ meV, respectively—an order of magnitude larger than that of the frustrated trion in the same bilayer. An out-of-plane electric field reduces this binding nearly twofold, which we attribute to field-induced redistribution of the hole between the layers. These findings establish layer and spin configurations as degrees of freedom for engineering strongly bound excitonic complexes in layered semiconductors.

## Introduction

Interlayer excitons in bilayer semiconductors have attracted considerable interest owing to their long lifetimes, permanent out-of-plane electric dipoles and electrically tunable energies [1–6]. These bilayers often exhibit type-II band alignment, either intrinsically or under an out-of-plane electric field, with the conduction-band minimum and valence-band maximum located in opposite layers [1,3]. Photoexcited electrons and holes therefore relax into opposite layers to form ground-state interlayer excitons (Fig. 1a). The spatial separation of the electron and hole reduces the optical oscillator strength of these excitons, making them difficult to detect by absorption or reflection spectroscopy [7,8]. As the lowest-energy excitonic states, however, they can acquire large populations and dominate the photoluminescence (PL) [1–3,9].

When additional charge carriers are introduced, interlayer excitons can bind to resident electrons or holes to form charged three-particle states known as interlayer trions [10–14]. Under electron doping in bilayers with type-II band alignment, resident electrons occupy the same layer as the photoexcited electrons (Fig. 1a,b). In this configuration, a resident electron experiences strong intralayer Coulomb repulsion from the photoexcited electron but only weak interlayer attraction to the spatially separated hole. This unfavorable balance between repulsion and attraction limits the trion binding energy [13]. We refer to such a state as a frustrated interlayer trion because the layer arrangement of the three carriers frustrates trion binding by enhancing electron–electron repulsion while weakening electron–hole attraction. Consistent with this picture, the reported binding energies of interlayer trions in $MoSe_2/WSe_2$ and $WSe_2/WS_2$ heterobilayers are only ~4.9 and ~6 meV [10,11], respectively.

The very layer arrangement that frustrates interlayer trion binding suggests a strategy for dramatically enhancing it: reversing the layer occupations of the photoexcited electron and hole while keeping the resident electron in the same layer (Fig. 1c,d). The photoexcited electron now resides in the opposite layer to the resident electron, whereas the photoexcited hole occupies the same layer as the resident electron. Consequently,

electron–electron repulsion is weakened by interlayer separation, while electron–hole attraction is strengthened by intralayer proximity. These two effects act cooperatively to promote substantially stronger trion binding. We therefore term the resulting state a cooperative interlayer trion because the layer arrangement of the three carriers simultaneously enhances Coulomb attraction and suppresses the competing repulsion. The contrast between these two trion configurations reveals a new strategy for engineering strongly bound excitonic complexes: exploiting the layer degree of freedom to selectively enhance attractive Coulomb interactions while suppressing repulsive ones.

Despite the prospect of substantially stronger binding, previous studies of interlayer trions have predominantly focused on the frustrated configuration associated with ground-state interlayer excitons [10,11,14–18]. Cooperative interlayer trions, by contrast, originate from excited-state interlayer excitons, whose low steady-state populations limit their PL intensity. Their detection in absorption is further hindered by the intrinsically weak optical oscillator strength of interlayer transitions. These limitations make cooperative interlayer trions particularly challenging to access through conventional optical spectroscopy, leaving their potential for strong binding largely unexplored.

In this work, we use reflectance spectroscopy to resolve both cooperative and frustrated interlayer trions in the same $MoS_2$ bilayer. After correcting for hybridization of the parent interlayer exciton with the intralayer B exciton, the cooperative trions have intrinsic optical binding energies of ~57–69 meV in the limit of zero electron density, an order of magnitude larger than the ~6 meV binding energy measured for the frustrated trion. By using helicity-resolved magneto-optical spectroscopy, we can distinguish two cooperative trion resonances with parallel and antiparallel electron spins, whose optical binding energies differ by 7–16 meV.

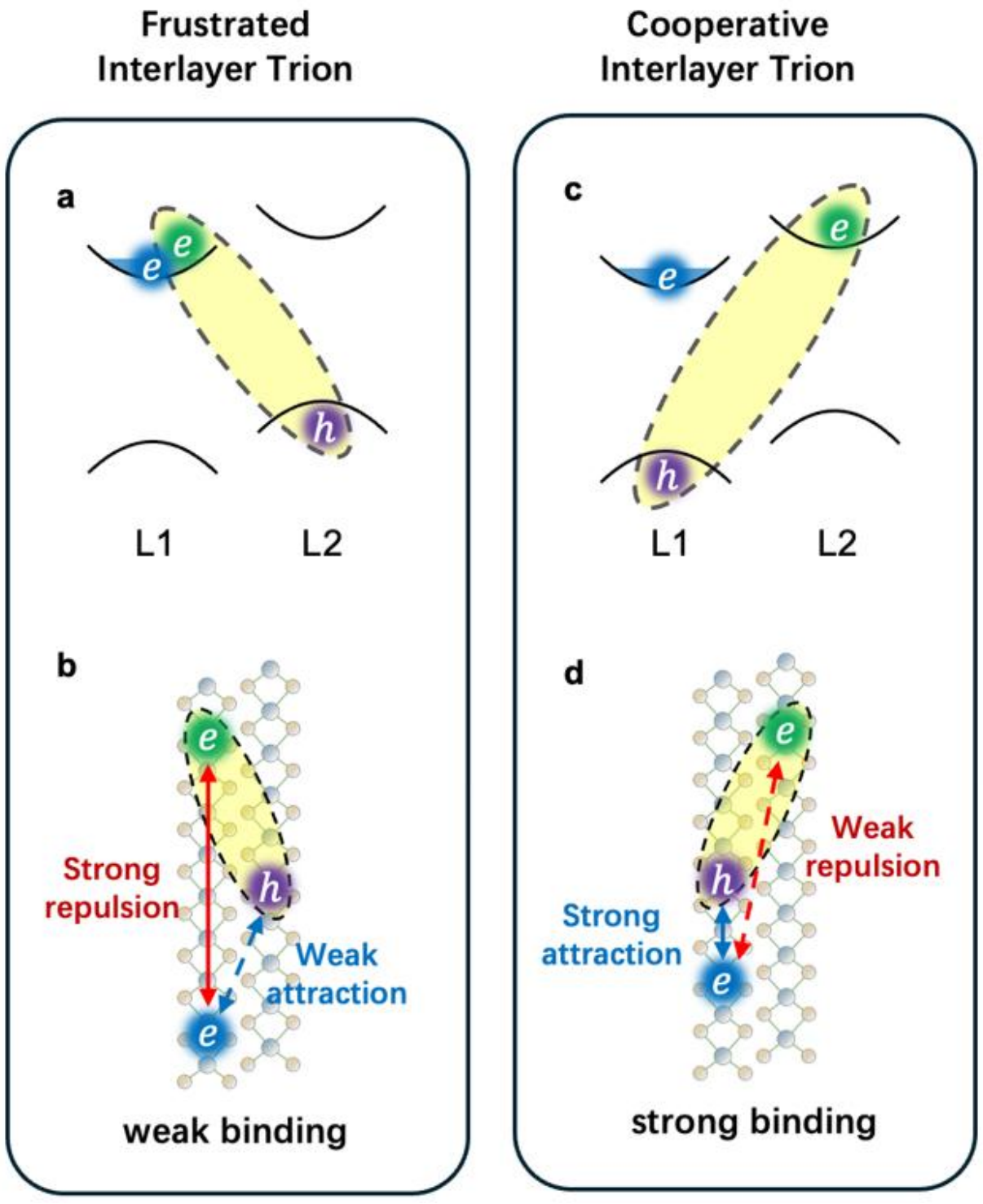

**Figure 1. Frustrated and cooperative interlayer trions in a bilayer with type-II band alignment.** **a,** Schematic band configuration of a frustrated interlayer trion. The yellow ellipse represents the photogenerated interlayer exciton, while the resident electron in the Fermi sea (blue) occupies the same layer as the photogenerated electron (green). **b,** Corresponding real-space configuration of the frustrated interlayer trion. The resident electron experiences strong intralayer repulsion from the photogenerated electron but weak interlayer attraction to the hole, resulting in weak trion binding. **c,d,** Schematic band configuration (c) and corresponding real-space configuration (d) of a cooperative interlayer trion, in which the resident electron occupies the same layer as the photogenerated hole. The resident electron experiences strong intralayer attraction to the hole but weak interlayer repulsion from the photogenerated electron, resulting in strong trion binding.

Remarkably, by increasing the magnitude of the out-of-plane electric field from 0.09 to 0.22 V/nm, we can reduce the cooperative trion binding energies nearly twofold, an effect we quantitatively account for by field-induced transfer of the hole between the layers. Our findings establish carrier layer configuration as a powerful degree of freedom for engineering strongly bound excitonic complexes, opening new opportunities for exploring enhanced Coulomb correlations and many-body phenomena in layered quantum materials.

## Results and discussion

We investigate dual-gated bilayer $MoS_2$ devices encapsulated in hexagonal boron nitride (BN), with thin graphite flakes serving as the gates and contact (Fig. 2a,b). Biasing the top and bottom gates independently allows separate control of the carrier density ($n$) and the perpendicular electric field ($F$). Reflectance spectra are collected from the $MoS_2$ region ($R_\mathrm{s}$) and an adjacent BN-encapsulated reference region without $MoS_2$ ($R_\mathrm{r}$). The reflectance contrast is defined as $\Delta R/R = (R_\mathrm{s} - R_\mathrm{r})/R_\mathrm{r}$. To resolve weak optical resonances, we calculate the second derivative of the reflectance contrast with respect to photon energy, $d^2(\Delta R/R)/dE_{ph}^2$.

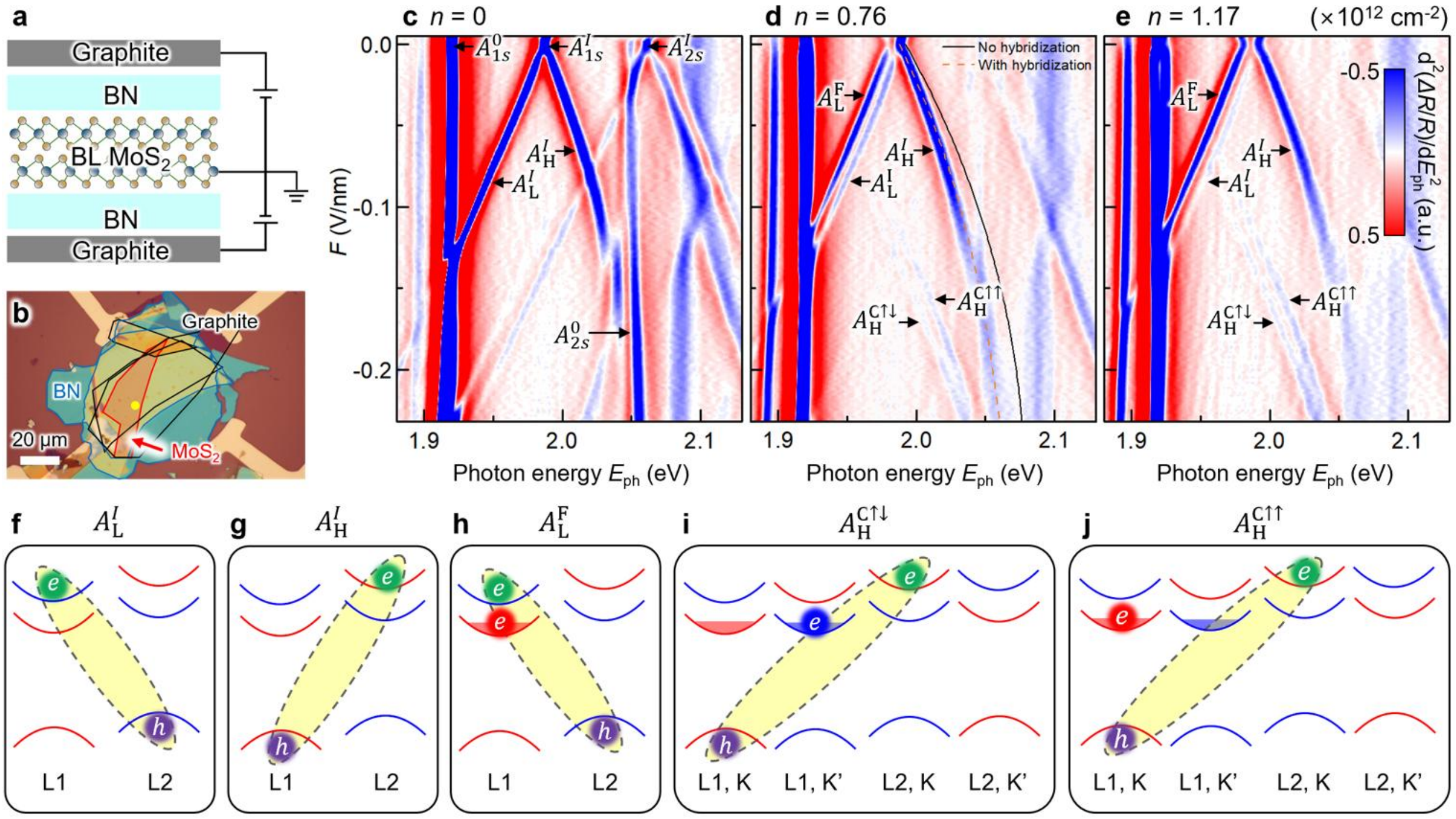

**Figure 2. Frustrated and cooperative interlayer trions in bilayer $MoS_2$. a,b,** Schematic (a) and optical micrograph (b) of a dual-gated, BN-encapsulated bilayer $MoS_2$ device (Device 1). **c–e,** Color maps of the second derivative of the reflectance contrast, $d^2(\Delta R/R)/dE_{ph}^2$, as a function of out-of-plane electric field at electron densities of $n = 0$ (c), $0.76 \times 10^{12}$ $\mathrm{cm}^{-2}$ (d), and $1.17 \times 10^{12}$ $\mathrm{cm}^{-2}$ (e). At charge neutrality (c), the spectra reveal the intralayer A-exciton $1s$ and $2s$ states ($A_{1s}^0$, $A_{2s}^0$) alongside the interlayer A-exciton $1s$ and $2s$ states ($A_{1s}^I$, $A_{2s}^I$). Under an applied electric field, the $A_{1s}^I$ state splits into lower-energy ($A_\mathrm{L}^I$) and higher-energy ($A_\mathrm{H}^I$) branches. At finite electron density (d), a frustrated interlayer trion ($A_\mathrm{L}^\mathrm{F}$) emerges below the lower-energy interlayer exciton ($A_\mathrm{L}^I$), while two cooperative interlayer trions ($A_\mathrm{H}^{\mathrm{C}\uparrow\downarrow}$, $A_\mathrm{H}^{\mathrm{C}\uparrow\uparrow}$) appear in association with the higher-energy branch ($A_\mathrm{H}^I$). At higher electron density (e), the $A_\mathrm{L}^I$ resonance weakens, whereas the frustrated and cooperative trion resonances remain clearly resolved. In panel d, we overlay the calculated $A_\mathrm{H}^I$ dispersion without (black solid line) and with (orange dashed line) hybridization with the intralayer B exciton. **f–j,** Schematic band configurations of the lower-energy (f) and higher-energy (g) interlayer excitons, the frustrated interlayer trion (h), and the two cooperative interlayer trions (i,j), distinguished by antiparallel (i) and parallel (j) spin alignments of the two electrons. Panels f–h show the K valley, and panels i and j show both the K and K′ valleys.

Figure 2c presents a color map of $d^2(\Delta R/R)/dE_{ph}^2$ as a function of out-of-plane electric field ($F$) at charge neutrality ($n = 0$). The spectra show the intralayer A-exciton $1s$ and $2s$ states ($A_{1s}^0$, $A_{2s}^0$), which exhibit negligible Stark shifts, alongside the interlayer A-exciton $1s$ and $2s$ states ($A_{1s}^I$, $A_{2s}^I$), which exhibit pronounced linear Stark shifts [4–6,19]. Under an applied electric field, the interlayer $A_{1s}^I$ exciton splits into lower-energy ($A_\mathrm{L}^I$) and higher-energy ($A_\mathrm{H}^I$) branches, whose corresponding band configurations are illustrated in Fig. 2f,g. Although interlayer excitons generally possess weak optical oscillator strengths owing to the spatial separation of electrons and holes, the interlayer A excitons in bilayer $MoS_2$ are clearly resolved in reflectance contrast spectroscopy [4–6,8,12]. Our previous studies have identified two factors underlying their enhanced optical visibility [19,20]. First, the hole wavefunction extends appreciably into the adjacent layer (Fig. 4b), imparting partial intralayer character to the interlayer excitons and thereby increasing their oscillator strength [8,19–21]. Second, the interlayer A excitons hybridize with the optically bright intralayer B exciton, further enhancing their optical response while also shifting their energies at large fields [5,8,19,22]. Together, these properties enable the optical detection of excited-state interlayer excitons and their associated trions.

At an electron density of $n = 0.76 \times 10^{12}\ \mathrm{cm}^{-2}$ (Fig. 2d), the neutral exciton resonances weaken owing to carrier-induced many-body effects, with the intralayer and interlayer $2s$ states ($A_{2s}^{0}$, $A_{2s}^{I}$) becoming particularly suppressed. Concurrently, new resonances emerge below the interlayer exciton branches, signaling the formation of interlayer trions. A prominent resonance ($A_{\mathrm{L}}^{\mathrm{F}}$) appears ~6 meV below the lower-energy interlayer exciton ($A_{\mathrm{L}}^{I}$). We identify this feature as a frustrated interlayer trion, whose carrier configuration is illustrated in Fig. 2h. In this configuration, the resident electron occupies the same layer as the photoexcited electron, experiencing strong intralayer electron–electron repulsion but weak interlayer attraction to the hole. This unfavorable balance of Coulomb interactions limits trion binding, consistent with the observed ~6 meV separation. Throughout this work, we define the optical trion binding energy as the energy difference between the parent interlayer exciton and the trion at the same electric field and electron density. At finite electron density, exciton–polaron effects may also contribute to this separation [23–27]. At large electric fields, the parent exciton $A_{\mathrm{H}}^{I}$ is further shifted by hybridization with the B exciton (solid and dashed lines in Fig. 2d), an effect that we will quantify and remove in the analysis of Fig. 4.

The frustrated interlayer trion $A_{\mathrm{L}}^{\mathrm{F}}$ becomes more prominent while the interlayer exciton $A_{\mathrm{L}}^{I}$ weakens as the electron density increases. At $n = 1.17 \times 10^{12}\ \mathrm{cm}^{-2}$ (Fig. 2e), the $A_{\mathrm{L}}^{I}$ interlayer exciton is strongly suppressed, whereas the frustrated trion remains prominent. Notably, the higher-energy interlayer exciton ($A_{\mathrm{H}}^{I}$) persists even at this elevated electron density. Consequently, the degeneracy between the two interlayer exciton branches ($A_{\mathrm{L}}^{I}$, $A_{\mathrm{H}}^{I}$) observed at charge neutrality evolves into a pair of resonances, the frustrated trion ($A_{\mathrm{L}}^{\mathrm{F}}$) and the higher-energy interlayer exciton ($A_{\mathrm{H}}^{I}$), which remain separated by a finite gap at zero electric field. This gap corresponds to the frustrated trion binding energy at zero field.

In striking contrast to the weakly bound frustrated trion, two additional trion resonances ($A_{\mathrm{H}}^{\mathrm{C}\uparrow\downarrow}$, $A_{\mathrm{H}}^{\mathrm{C}\uparrow\uparrow}$) emerge far below the higher-energy interlayer exciton ($A_{\mathrm{H}}^{I}$). The two resonances become discernible at $|F| \gtrsim 0.07\ \mathrm{V/nm}$ and blueshift together with $A_{\mathrm{H}}^{I}$ as the field magnitude increases. Their optical binding energies, 24–79 meV depending on electric field and electron density (Supplementary Fig. S10k-o), exceed the ~6 meV binding of the frustrated trion by up to an order of magnitude. We attribute these resonances to cooperative interlayer trions (Fig. 2i,j). Unlike in the frustrated configuration, the resident electron occupies the same layer as the photoexcited hole, while the photoexcited electron resides in the opposite layer. This cooperative arrangement strengthens the intralayer electron–hole attraction and weakens the interlayer electron–electron repulsion, thereby promoting substantially stronger trion binding. The contrasting energy scales of the frustrated and cooperative trions, observed within the same bilayer, highlight the decisive role of carrier layer configuration in determining trion binding.

The two cooperative trion resonances correspond to distinct spin configurations of the constituent carriers [28]. Owing to spin–valley coupling in bilayer $MoS_2$, the resident and photoexcited electrons can have either parallel or antiparallel spins. We label the two resonances by the spin of the resident electron relative to that of the photoexcited electron, which equals the spin of the valence electron removed in the optical transition: spin-antiparallel ($A_{\mathrm{H}}^{\mathrm{C}\uparrow\downarrow}$; Fig. 2i) and spin-parallel ($A_{\mathrm{H}}^{\mathrm{C}\uparrow\uparrow}$; Fig. 2j). Because the two electrons reside in different layers, their small spatial overlap suppresses electron–electron exchange. Instead, the two configurations differ in the intralayer pair formed by the resident electron and the photogenerated hole. In $A_{\mathrm{H}}^{\mathrm{C}\uparrow\uparrow}$, the resident electron is valley- and spin-matched to the hole. This allows a short-range, repulsive electron–hole exchange interaction that raises the trion resonance energy and reduces its binding. In $A_{\mathrm{H}}^{\mathrm{C}\uparrow\downarrow}$, this valley and spin matching is absent, and the electron-hole exchange interaction becomes weak. Consequently, $A_{\mathrm{H}}^{\mathrm{C}\uparrow\uparrow}$ lies closer to the parent interlayer exciton than $A_{\mathrm{H}}^{\mathrm{C}\uparrow\downarrow}$. We therefore assign the higher- and lower-energy trion lines in Fig. 2d,e to $A_{\mathrm{H}}^{\mathrm{C}\uparrow\uparrow}$ and $A_{\mathrm{H}}^{\mathrm{C}\uparrow\downarrow}$, respectively. The sizable splitting of 7–16 meV between them is consistent with strong intralayer overlap between the resident electron and the hole (Supplementary Fig. S10u-y). By contrast, no comparable splitting is resolved for the frustrated trion $A_{\mathrm{L}}^{\mathrm{F}}$. There, the resident electron and the hole occupy different layers, so their exchange interaction is strongly suppressed, and any residual splitting is expected to be small compared with its ~6 meV binding energy and spectral linewidth.

## Spin configurations of cooperative interlayer trions

To test these assignments, we performed helicity-resolved reflectance spectroscopy under an out-of-plane magnetic field of $B = 9\ \mathrm{T}$. Figures 3a,b present the electric-field-dependent spectra measured with left-handed ($\sigma^-$) and right-handed ($\sigma^+$) circularly polarized light, respectively, at a fixed electron density of $n = 1.34 \times 10^{12}\ \mathrm{cm}^{-2}$. In the experimental results, the two helicities favor different cooperative trions: the lower-energy, spin-antiparallel trion ($A_{\mathrm{H}}^{\mathrm{C}\uparrow\downarrow}$) dominates under $\sigma^-$ excitation, whereas the higher-energy, spin-parallel trion ($A_{\mathrm{H}}^{\mathrm{C}\uparrow\uparrow}$) dominates under $\sigma^+$ excitation.

This helicity selectivity follows from the layer- and valley-dependent band structure of bilayer $MoS_2$ under combined electric and magnetic fields (Fig. 3c,d) [6,29]. The perpendicular electric field lifts the layer degeneracy, favoring electron occupation in layer 1 (L1), while the magnetic field lifts the valley degeneracy, favoring the K′ valley over the K valley in L1. The resident electrons therefore favorably occupy the K′ valley of L1. Symmetry analysis has established that K- and K′-valley interlayer A excitons couple selectively to $\sigma^-$ and $\sigma^+$ light, respectively. Under $\sigma^-$ excitation, a K-valley interlayer exciton binds a resident electron from the K′ valley; the resident electron and the hole are then valley- and spin-mismatched, forming $A_{\mathrm{H}}^{\mathrm{C}\uparrow\downarrow}$ (Fig. 3c). Under $\sigma^+$ excitation, a K′-valley interlayer exciton binds a resident electron from the same valley; the resident electron and the hole are then valley- and spin-matched, forming $A_{\mathrm{H}}^{\mathrm{C}\uparrow\uparrow}$ (Fig. 3d). Reversing the magnetic field to B = −9 T reverses the helicity dependence (Supplementary Fig. S9). The observed helicity selectivity thus provides independent spectroscopic evidence for the distinct valley and spin configurations of the two cooperative trions.

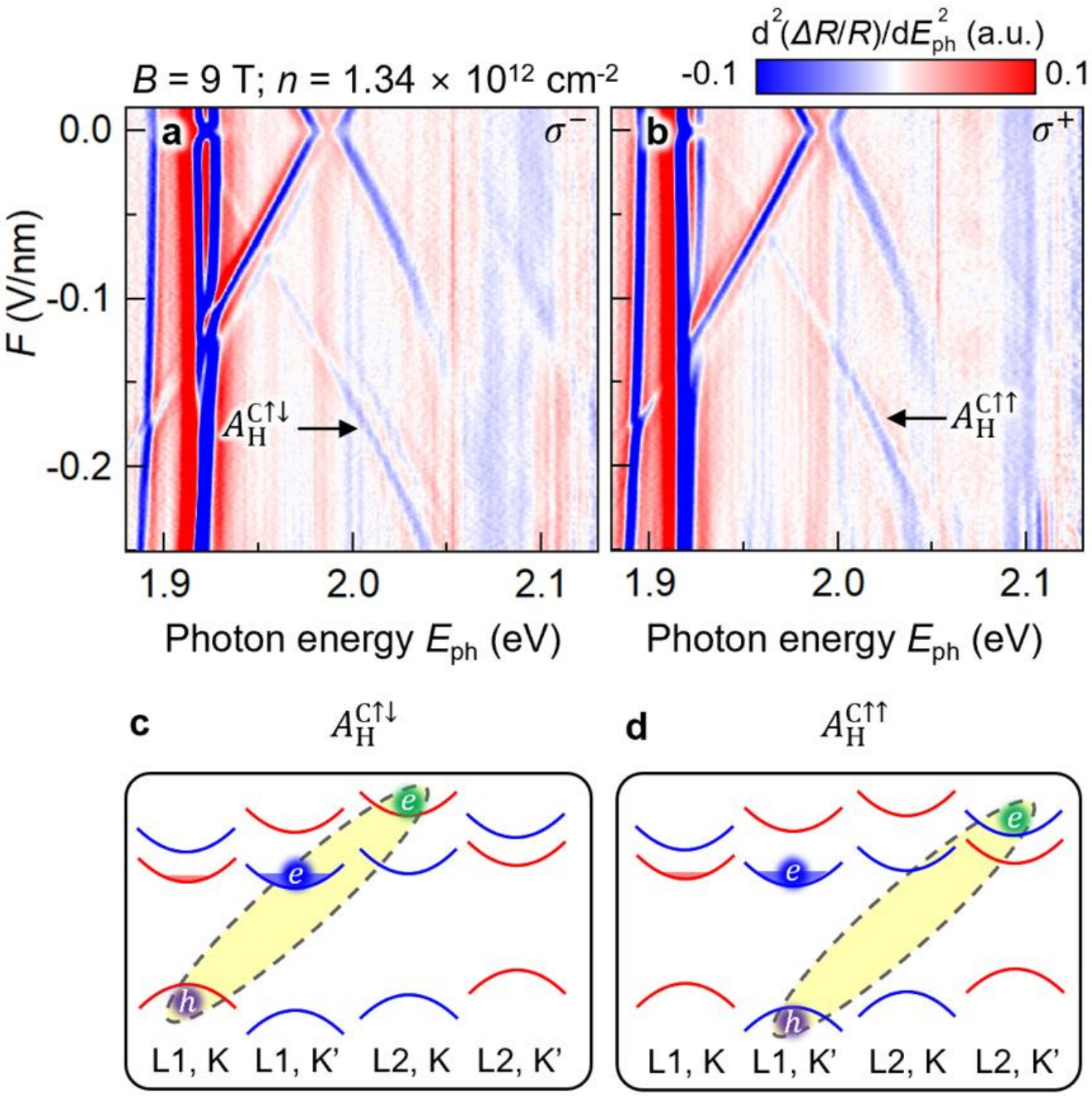

**Figure 3. Spin-antiparallel and spin-parallel cooperative interlayer trions in bilayer $MoS_2$. a,b,** Color maps of the second derivative of the reflectance contrast, $d^2(\Delta R/R)/dE_{ph}^2$, as a function of out-of-plane electric field at a fixed electron density $n = 1.34 \times 10^{12}\ \mathrm{cm}^{-2}$, measured under an out-of-plane magnetic field of $B = 9\ \mathrm{T}$ using left-handed ($\sigma^-$, a) and right-handed ($\sigma^+$, b) circularly polarized light. Left-handed excitation ($\sigma^-$) preferentially reveals the spin-antiparallel trion ($A_{\mathrm{H}}^{\mathrm{C}\uparrow\downarrow}$), whereas right-handed excitation ($\sigma^+$) preferentially reveals the spin-parallel trion ($A_{\mathrm{H}}^{\mathrm{C}\uparrow\uparrow}$). Arrows mark the dominant trion in each map. **c,d,** Schematic band configurations of the spin-antiparallel (c) and spin-parallel (d) trions. The arrows in each state label indicate the spin alignment of the two electrons.

We note that the valley polarization of the resident electrons is incomplete under our experimental conditions. $B = 9\ \mathrm{T}$ is the highest field available in our setup, and $n = 1.34 \times 10^{12}\ \mathrm{cm}^{-2}$ is near the lowest density at which the cooperative trions are clearly resolved. At this field and density, the $\mathrm{K}'$ valley is estimated to contain about 63% of the resident electrons in L1 (Supplementary Section 4). The minority configuration therefore remains weakly visible: a weak $A_{\mathrm{H}}^{\mathrm{C}\uparrow\uparrow}$ line persists alongside the dominant $A_{\mathrm{H}}^{\mathrm{C}\uparrow\downarrow}$ line under $\sigma^-$ excitation.

## Electric-field and density dependence of binding energies

Having identified the spin and valley configurations of the two cooperative trions, we next examine how their binding energies depend on the out-of-plane electric field. Because $A_{\mathrm{H}}^{\mathrm{I}}$ hybridizes with the intralayer B exciton, its energy—and hence the measured trion separation—includes a hybridization-induced shift. Our exciton model [19] accounts for both the field-induced interlayer hole transfer and this hybridization. In Fig. 2d and Supplementary Fig. S10a–j, the dashed and solid curves show the calculated $A_{\mathrm{H}}^{I}$ dispersion with and without hybridization, respectively. Their difference grows with field, from 4.6 meV at $F = 0$ to 16.9 meV at the largest fields; where the cooperative trions are resolved ($|F| \gtrsim 0.07\ \mathrm{V/nm}$), it is 10.5–16.9 meV. We correct for this shift by adding the calculated energy difference to the measured trion separation at each field. Figure 4a shows the resulting binding energies of the spin-antiparallel ($A_{\mathrm{H}}^{\mathrm{C}\uparrow\downarrow}$) and spin-parallel ($A_{\mathrm{H}}^{\mathrm{C}\uparrow\uparrow}$) trions at two representative electron densities (all five densities are shown in Supplementary Fig. S10p-t). Both binding energies decrease markedly with increasing field magnitude: over $|F| \approx 0.09 - 0.22$ V/nm, the binding energy of $A_{\mathrm{H}}^{\mathrm{C}\uparrow\downarrow}$ drops from 72 to 44 meV at $n = 0.76 \times 10^{12}\ \mathrm{cm}^{-2}$ and from 92 to 61 meV at $n = 2.33 \times 10^{12}\ \mathrm{cm}^{-2}$, while the splitting between the two spin configurations persists (Supplementary Fig. S10u–y).

We attribute this pronounced reduction to the field-induced redistribution of the hole wavefunction between the two layers (Fig. 4b). Our previous first-principles calculations [19] showed that an out-of-plane electric field induces strong interlayer hybridization of the valence-band states in bilayer $MoS_2$, progressively transferring the hole wavefunction from its original layer to the adjacent layer. Similar field-driven interlayer hole transfer has also been reported in bilayer $WSe_2$ [20]. This redistribution weakens the strong intralayer attraction between the resident electron and the photogenerated hole in favour of the weaker interlayer attraction, thereby reducing the cooperative binding. Our calculations predict that the hole is shared nearly equally between the two layers at $|F| = 0.23$ V/nm [19]. Quantitatively, the corrected binding energies are well described by $E_{\mathrm{b}}(F) = E_{\mathrm{b}}(0)\,P_{\mathrm{L1}}(F)/P_{\mathrm{L1}}(0)$, where $P_{\mathrm{L1}}(F)$ is the calculated probability of finding the hole in L1 (top axis of Fig. 4a) and the zero-field binding energy $E_{\mathrm{b}}(0)$ is the only fit parameter for each spin branch and density (solid curves in Fig. 4a; Supplementary Fig. S10p–t). This agreement identifies field-induced hole transfer as the microscopic mechanism underlying the pronounced electrical tunability of the cooperative trions.

The binding energies also increase with electron density (Fig. 4a,c). Similar behaviour is widely observed for intralayer trions in doped monolayer transition-metal dichalcogenides and is commonly understood within the exciton-polaron framework [23–26,30]. As the electron density increases, interactions between the photoexcited exciton and the Fermi sea of resident electrons become increasingly important, and the isolated three-particle picture becomes insufficient [25–27]. The exciton and trion resonances then evolve into two polaron branches, whose separation grows with carrier density [24,25], producing an apparent enhancement of the trion binding energy. To remove this many-body contribution, we extrapolate the zero-field binding energies from Supplementary Fig. S10p–t to zero density (Fig. 4c), obtaining intrinsic binding energies of $69.4 \pm 3.5$ meV for $A_{\mathrm{H}}^{\mathrm{C}\uparrow\downarrow}$ and $57.4 \pm 2.1$ meV for $A_{\mathrm{H}}^{\mathrm{C}\uparrow\uparrow}$. Both values are comparable to the measured energy separation between the interlayer and intralayer A excitons (69 meV) [19]. This agreement arises because each cooperative trion contains an intralayer electron–hole pair formed by the resident electron and the hole. The large binding energy relative to the interlayer exciton therefore comes mainly from the stronger binding of this intralayer pair, with only a small additional contribution from the photogenerated electron in the adjacent layer. The ~12 meV difference between the two branches reflects the intralayer electron–hole exchange interaction discussed above.

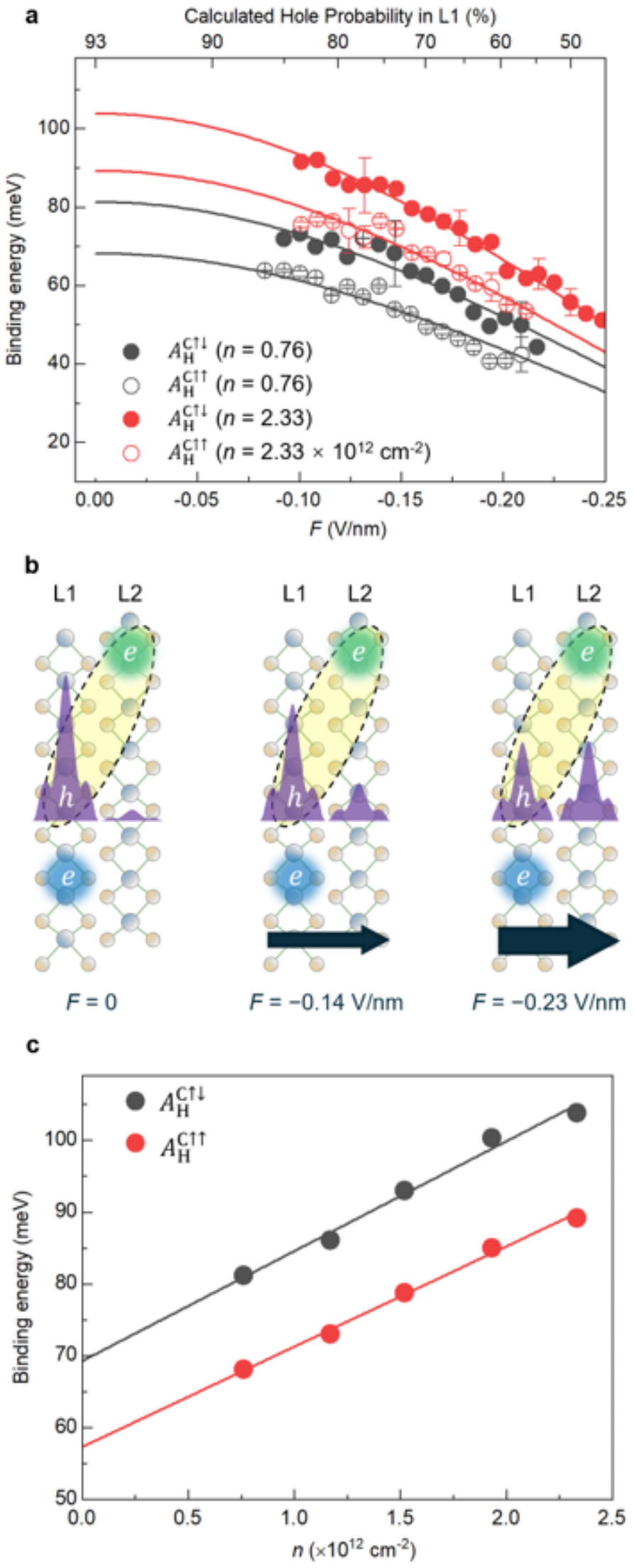

**Figure 4. Electric-field dependence of the optical binding energies of cooperative interlayer trions in bilayer $MoS_2$. a,** Optical binding energies of the spin-antiparallel ($A_H^{C\uparrow\downarrow}$, filled symbols) and spin-parallel ($A_H^{C\uparrow\uparrow}$, open symbols) trions, excluding the hybridization effect with the intralayer B exciton, as shown in Supplementary Fig. S10p–t. At each electric field, we add to the measured separation between the higher-energy interlayer exciton and the corresponding trion resonance the difference between the calculated parent-exciton energies with hole transfer alone and with hybridization. This correction removes the hybridization-induced shift of the parent exciton. Black and red symbols denote electron densities of $n = 0.76 \times 10^{12}$ and $2.33 \times 10^{12}$ $cm^{-2}$, respectively. The bottom axis shows the out-of-plane electric field, and the top axis gives the corresponding calculated probability of finding the hole in layer 1 (L1). The solid curves are fits proportional to the calculated hole probability in L1, with the zero-field binding energy as the fit parameter for each spin branch and density. **b,** Schematic of the hole wavefunction (purple) at electric fields $F$ = 0, −0.14, −0.23 V/nm. As the field magnitude increases, the hole wavefunction extends farther from L1, which contains the resident electron (blue), into layer 2 (L2), which contains the photogenerated electron (green). **c,** Binding energies of $A_H^{C\uparrow\downarrow}$ and $A_H^{C\uparrow\uparrow}$ as a function of electron density $n$ at zero electric field. Solid lines are linear fits, yielding binding energies of $69.4 \pm 3.5$ meV and $57.4 \pm 2.1$ meV, respectively, at $n = 0$, where the uncertainties are two standard errors of the fitted intercepts.

## Conclusion

In summary, we have demonstrated a distinct class of cooperative interlayer trions in bilayer MoS2, whose intrinsic binding energies reach 57.4–69.4 meV, an order of magnitude larger than those of frustrated interlayer trions in the same bilayer. By combining electric-field-dependent reflectance spectroscopy with helicity-resolved magneto-optical measurements, we identify their spin–valley configurations, resolve their spin-dependent splitting, and demonstrate pronounced electrical tunability of their binding energies, which we quantitatively account for by field-induced interlayer hole transfer. These findings suggest a design principle for engineering excitonic complexes: the spatial arrangement of electrons and holes across atomic layers can be exploited to enhance attractive Coulomb interactions while suppressing competing repulsion. Beyond the specific case of bilayer $MoS_2$, this principle may be extended to other layered semiconductors and van der Waals heterostructures, where layer hybridization, carrier density, and spin–valley degrees of freedom offer additional opportunities for controlling few-body and many-body correlations. Our work thus identifies layer configuration as a powerful design parameter for strongly interacting excitonic matter, opening new avenues for exploring electrically programmable excitonic complexes and correlated quantum states in two-dimensional materials.

Note added. Two related preprints on interlayer exciton polarons in bilayer $MoS_2$ were posted [31,32] several months after our experiments were completed.

## Data availability

The data supporting the findings of this study are available from the corresponding authors upon reasonable request.

## Acknowledgements

C.H.L. acknowledges support from the National Science Foundation (NSF) Division of Materials Research CAREER award no. 1945660 and from the American Chemical Society Petroleum Research Fund (grant no. 61640-ND6). K.W. and T.T. acknowledge support from the JSPS KAKENHI (grant nos. 21H05233 and 23H02052), JST CREST (grant no. JPMJCR24A5) and the World Premier International Research Center Initiative (WPI), MEXT, Japan. N.M.G. and S.C. were supported by ARO MURI grant no. W911NF-24-1-0292 and the Army Research Office Electronics Division award no. W911NF-21-1-0260. N.M.G. was also supported by the Presidential Early Career Award for Scientists and Engineers (PECASE) through the Air Force Office of Scientific Research (award no. FA9550-20-1-0097). H.Y. and A.Y.J. acknowledge support from the donors of the ACS Petroleum Research Fund under Doctoral New Investigator (DNI) Grant #68101-DNI5.

## Author contributions

Z.X. fabricated the devices. Z.X. and S.C. performed the experiments and data analysis. Z.X. and H.Y. conducted measurements under magnetic fields. A.Y.J. provided support for the magneto-cryostat measurements. K.W. and T.T. provided the BN crystals. N.M.G. and C.H.L. supervised the research. C.H.L. wrote the manuscript with input from all authors.